\documentclass[letterpaper]{article} 
\usepackage[preprint]{aaai2027} 
\usepackage[hyphens]{url} 
\usepackage{graphicx} 
\usepackage{natbib} 
\usepackage{caption} 
\usepackage{amsmath}
\usepackage{amssymb}
\usepackage{booktabs}
\usepackage{multirow}
\usepackage{cuted}

\makeatletter
\let\cuted@@makecol\@makecol
\def\@makecol{%
  \ifvoid\aaai@thanksins\else
    \setbox\footins\vbox{%
      \boxmaxdepth\@maxdepth
      \ifvoid\footins\else\unvbox\footins\fi
      \unvbox\aaai@thanksins}%
  \fi
  \ifvoid\aaai@copyrightins\else
    \setbox\footins\vbox{%
      \boxmaxdepth\@maxdepth
      \ifvoid\footins\else\unvbox\footins\fi
      \vskip 2pt
      \unvbox\aaai@copyrightins}%
  \fi
  \cuted@@makecol
}
\makeatother

\newcommand{\HSIDOverallRows}{%
\multicolumn{7}{l}{\textit{Reference baselines}} \\%
\HSIDReferenceRows
\midrule%
\multicolumn{7}{l}{\textit{Backbone-wise BASIS comparison}} \\%
\HSIDPrimaryRows
}

\newcommand{\HSIDPrimaryRows}{%
\multicolumn{7}{l}{KGCL} \\%
\quad Native KG & $.0282$ & $.0169$ & $\underline{.0897}$ & $\underline{.0548}$ & $.0716$ & $.0897$ \\%
\quad $+$ BASIS & $\underline{.0729}$ & $\underline{.0456}$ & $\mathbf{.0930}$ & $\mathbf{.0563}$ & $.0831$ & $.1032$ \\%
\midrule%
\multicolumn{7}{l}{KGIN} \\%
\quad Native KG & $.0279$ & $.0144$ & $.0648$ & $.0386$ & $.0826$ & $.1015$ \\%
\quad $+$ BASIS & $.0713$ & $.0426$ & $.0720$ & $.0417$ & $\underline{.0902}$ & $\underline{.1098}$ \\%
\midrule%
\multicolumn{7}{l}{KGRec} \\%
\quad Native KG & $.0304$ & $.0162$ & $.0622$ & $.0371$ & $.0710$ & $.0880$ \\%
\quad $+$ BASIS & $\mathbf{.0741}$ & $\mathbf{.0475}$ & $.0703$ & $.0409$ & $.0845$ & $.0997$ \\%
}

\newcommand{\HSIDReferenceRows}{%
NGCF & $.0252$ & $.0135$ & $.0583$ & $.0344$ & $.0439$ & $.0524$ \\%
LightGCN & $.0336$ & $.0173$ & $.0833$ & $.0505$ & $.0703$ & $.0873$ \\%
GDCF & $.0339$ & $.0209$ & $.0393$ & $.0224$ & $.0513$ & $.0690$ \\%
RippleNet & $.0342$ & $.0174$ & $.0793$ & $.0477$ & $.0691$ & $.0732$ \\%
KGAT & $.0340$ & $.0171$ & $.0803$ & $.0483$ & $.0874$ & $.0915$ \\%
LKGR & $.0296$ & $.0158$ & $.0518$ & $.0300$ & $.0639$ & $.0703$ \\%
KMDCL & $.0344$ & $.0173$ & $.0796$ & $.0480$ & $.0896$ & $.1010$ \\%
MKGCL & $.0262$ & $.0144$ & $.0884$ & $.0537$ & $.0723$ & $.0831$ \\%
SPARK & $.0292$ & $.0163$ & $.0552$ & $.0322$ & $.0681$ & $.0729$ \\%
SGL & $.0361$ & $.0202$ & $.0881$ & $.0541$ & $.0892$ & $.1003$ \\%
SimGCL & $.0354$ & $.0197$ & $.0881$ & $.0540$ & $.0887$ & $.0991$ \\%
AdaMCL & $.0365$ & $.0204$ & $.0882$ & $.0541$ & $\mathbf{.0926}$ & $\mathbf{.1132}$ \\%
}

\newcommand{\HSIDPathwayRows}{%
BASIS & $.0729$ & $.0456$ & $.0930$ & $.0563$ \\%
\midrule%
w/o SID interface & $.0282$ & $.0169$ & $.0897$ & $.0548$ \\%
w/o anchor and SoftSID & $.0292$ & $.0171$ & $.0908$ & $.0554$ \\%
w/o hard SID graph & $.0409$ & $.0241$ & $.0873$ & $.0512$ \\%
w/o SoftSID & $.0614$ & $.0387$ & $.0897$ & $.0546$ \\%
\midrule%
w/o $\mathcal L_{path}$ & $.0331$ & $.0190$ & $.0812$ & $.0497$ \\%
w/o $\mathcal L_{graph}$ & $.0313$ & $.0183$ & $.0803$ & $.0506$ \\%
}

\newcommand{\HSIDLevelRows}{%
Level 0 only & $.0213$ & $.0147$ & $.0531$ & $.0312$ \\%
Level 1 only & $.0318$ & $.0186$ & $.0731$ & $.0406$ \\%
Level 2 only & $.0729$ & $.0456$ & $.0930$ & $.0563$ \\%
Level 1+2 & $.0466$ & $.0280$ & $.0859$ & $.0512$ \\%
All levels & $.0510$ & $.0317$ & $.0782$ & $.0484$ \\%
}

\newcommand{\HSIDLongtailRows}{%
MIND-F & Native KG & $.0005$ & $.0021$ & $.0913$ \\%
MIND-F & $+$ SID Graph & $.0011$ & $.0045$ & $.0447$ \\%
MIND-F & $+$ L2 Anchor & $.0027$ & $.0077$ & $.1036$ \\%
MIND-F & $+$ BASIS & $.0020$ & $.0055$ & $.1228$ \\%
Alibaba & Native KG & $.0036$ & $.0128$ & $.1412$ \\%
Alibaba & $+$ SID Graph & $.0000$ & $.0135$ & $.1528$ \\%
Alibaba & $+$ L2 Anchor & $.0000$ & $.0130$ & $.1512$ \\%
Alibaba & $+$ BASIS & $.0080$ & $.0136$ & $.1507$ \\%
}

\title{BASIS: Bridging Hard and Soft Semantic IDs for Graph-based Recommendation}
\author{
Yang Cao\textsuperscript{\rm 1,2},
Wei Zhang\textsuperscript{\rm 1,2}\corresponding
}
\affiliations{
\textsuperscript{\rm 1} East China Normal University, Shanghai 200062, China\\
\textsuperscript{\rm 2} Shanghai Innovation Institute, Shanghai 200231, China\\
\texttt{caoyang99775@gmail.com}, \texttt{zhangwei.thu2011@gmail.com}
}

\begin{document}
\maketitle

\begin{abstract}
Knowledge graphs (KGs) enrich recommender systems with explicit item semantics, but their effectiveness depends on the coverage and distribution of item-side relational evidence. In real-world KGs, some items have rich semantic neighborhoods, whereas others receive few or no informative relations. Existing knowledge-aware recommenders improve the encoding of observed graph structures, but remain constrained by the relations available in the original KG. Content-based Semantic IDs (SIDs) provide catalog-wide discrete representations, yet content-only quantization is not guaranteed to preserve KG-induced item relations.
BASIS is a KG-guided hierarchical SID framework that treats the observed KG as a relational teacher and transfers the learned semantics to graph-based recommendation through a frozen--adaptive dual interface. BASIS first learns residual semantic codes from item content, while shared-entity consistency and graph-level alignment organize the discrete space according to KG evidence. It then converts selected hard codes into typed item-to-code edges and initializes the corresponding code entities with pretrained codebook vectors, which remain frozen as stable semantic anchors. In parallel, a differentiable SoftSID pathway adapts a separate codebook copy to recommendation supervision and injects the resulting semantic representation as a residual item feature.
Experiments on MIND-F, Alibaba-iFashion-small, and KGRec-Sound with multiple knowledge-aware recommendation backbones show that BASIS consistently improves all three native backbones. The gains are most pronounced on MIND-F, where item-side KG coverage is sparse, and remain significant on Alibaba and KGRec-Sound under denser KG regimes. Further analyses demonstrate that semantic anchoring is more effective than merely adding SID connectivity, while restricted SoftSID adaptation adds complementary gains without overwriting the transferred semantic reference.
\end{abstract}

\section{Introduction}
\begin{figure}[t!]
  \centering
  \includegraphics[width=0.88\columnwidth]{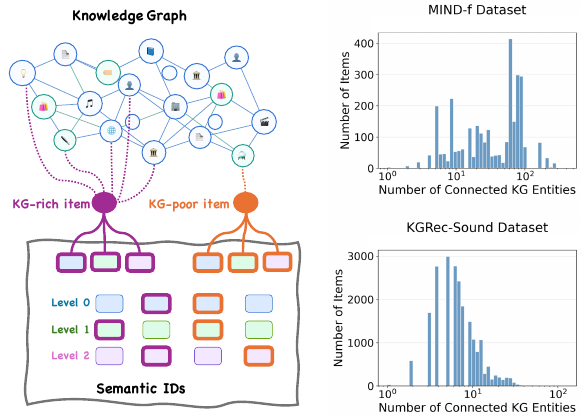}
  \caption{Left: contrast between native KG connectivity and hierarchical Semantic IDs. In the KG, item-side degrees are unstable---some items link to many entities while others have few or none. SIDs assign every item exactly one code per level, providing uniform semantic connectivity. Right: empirical item-degree distributions on two datasets confirm this imbalance, motivating a catalog-wide semantic interface.}
  \label{fig:motivation}
\end{figure}
Modern recommender systems rely heavily on user--item interactions, making item representations vulnerable to sparse collaborative supervision. Knowledge graphs (KGs) alleviate this by connecting items with typed entities and relations~\cite{guo2020survey,zhang2024review}. A rich line of work---from embedding methods~\cite{zhang2016collaborative,wang2019multi}, path-based propagation~\cite{wang2018ripplenet}, to graph neural recommenders~\cite{wang2019knowledge,wang2019kgnnls,wang2019kgat,wang2021learning} and contrastive/rationalization approaches~\cite{yang2022knowledge,yang2023knowledge}---has steadily improved KG-aware recommendation. However, these methods obtain item semantics primarily through explicit item--entity connections, whose item-side degrees are highly uneven---some items link to many entities while others have few or none (Figure~\ref{fig:motivation}). This structural imbalance creates a semantic gap that is difficult to close within the KG itself: enriching the graph requires costly manual curation or external entity alignment, and even augmented triples may still leave the catalog's long tail under-covered. Meanwhile, item content---text descriptions, visual embeddings, or audio features---is available for every catalog item regardless of its native KG degree. A representation scheme that organizes content into discrete structures reflecting KG relational evidence could therefore bridge this gap without requiring additional graph curation.

Content-enhanced methods compensate for sparse structure by injecting modality features~\cite{wei2019mmgcn}, learning latent item graphs~\cite{zhang2021mining}, freezing content-derived graphs~\cite{zhou2023tale}, or reconstructing connectivity for cold-start items~\cite{kim2024content}. Yet they mainly expose content as continuous features or inferred similarity edges, which can be dense and noisy. Hierarchical Semantic IDs (SIDs) offer a different interface: each item is mapped to an ordered tuple of discrete codes~\cite{rajput2023recommender}, where shared codes serve as reusable prototypes that can be introduced as graph entities without asserting unobserved factual triples. Recent SID research further shows that content reconstruction alone is insufficient---collaborative~\cite{zheng2024adapting,wang2024learnable}, contrastive~\cite{zhu2024cost}, behavioral~\cite{wang2024eager}, graph-structural~\cite{luo2025node}, and differentiable~\cite{fu2026differentiable} signals all improve SID quality for downstream tasks~\cite{mei2025semantic,singh2024better}. Concretely, the missing piece is supervision: existing SID tokenizers are guided by content reconstruction or collaborative co-occurrence, neither of which captures the typed relational structure encoded in the KG. Introducing KG-guided codes as shared graph entities further requires that the transferred semantics remain stable during recommendation training, which optimizes for ranking rather than semantic fidelity. However, none of these methods instantiate KG-guided codes as shared graph entities with frozen semantic anchors while adapting a separate soft copy for ranking. This motivates the central question:

\begin{quote}
\textbf{Can an observed KG supervise a catalog-wide hierarchical SID space that preserves relational semantics, transfers them through graph structure, and remains adaptable to recommendation objectives?}
\end{quote}

We propose \textbf{BASIS}, a framework that treats the observed KG as a relational teacher for SID learning. A residual-quantized autoencoder maps item content into discrete codes; shared-entity path consistency and graph alignment organize the code space according to KG evidence. The \textbf{Hard SID pathway} converts selected codes into typed item-to-code edges with frozen semantic anchors, while the \textbf{SoftSID pathway} computes differentiable assignments over a separate adaptive codebook copy, injecting a continuous residual. Recommendation gradients are restricted to the adaptive copy, so transferred semantics remain stable while the model adapts to ranking.

We evaluate on MIND-F~\cite{wu2020mind}, Alibaba-iFashion-small~\cite{wang2021learning}, and KGRec-Sound~\cite{oramas2017sound} with three KG-aware backbones. Our main contributions are:
\begin{itemize}
  \item \textbf{KG-guided SID learning as relational distillation.} Shared entities and KG neighborhoods supervise a content-addressable residual code space, transferring relational evidence across the catalog.
  \item \textbf{A frozen--adaptive dual SID interface.} Hard SID tokens form regular graph connections with frozen anchors; differentiable SoftSID provides restricted recommendation-aware adaptation.
  \item \textbf{Comprehensive evaluation.} Experiments clarify the roles of SID connectivity, semantic anchoring, code granularity, and adaptation scope, demonstrating consistent improvements across all configurations.
\end{itemize}

\section{Related Work}

\subsection{Knowledge-Aware Graph Recommendation}
KG-aware methods enrich item representations through embedding~\cite{zhang2016collaborative,wang2019multi}, path propagation~\cite{wang2018ripplenet}, and graph neural networks~\cite{wang2019knowledge,wang2019kgnnls,wang2019kgat,wang2021learning}. Recent advances improve robustness via contrastive learning~\cite{yang2022knowledge,yang2023knowledge}, diffusion-based augmentation~\cite{li2025mask,yuan2025hek}, and mixed-curvature geometry~\cite{wang2023mixed,zhang2024mixed,wang2025spark,zhu2026curvgcl}. These methods improve the encoding of observed KG structures, but item semantics remain tied to explicit graph edges. BASIS instead distills KG evidence into a content-addressable discrete space assignable to every item.

\subsection{Content-Enhanced Graph Recommendation}
Content-enhanced methods inject modality features into GNNs~\cite{wei2019mmgcn}, learn latent item--item graphs~\cite{zhang2021mining}, freeze content-derived structures~\cite{zhou2023tale}, or reconstruct connectivity for cold-start items~\cite{kim2024content}. These approaches expose content as continuous features or inferred edges, which can be dense and noisy. BASIS instead learns a finite hierarchy of shared discrete codes organized by KG evidence and introduces them as typed semantic entities, providing regular connectivity without asserting unobserved facts.

\subsection{Semantic IDs and Vector Quantization}
VQ-VAE~\cite{van2017neural} and RQ-VAE~\cite{lee2022autoregressive} map continuous representations to discrete prototypes. In recommendation, SIDs serve as transferable representations~\cite{hou2023learning}, generative retrieval targets~\cite{rajput2023recommender}, content-collaborative identifiers~\cite{wang2024content}, or ranking features for long-tail generalization~\cite{singh2024better}. Recent work aligns tokenization with collaborative~\cite{zheng2024adapting,wang2024learnable}, contrastive~\cite{zhu2024cost}, behavioral~\cite{wang2024eager}, graph-structural~\cite{luo2025node}, and differentiable~\cite{fu2026differentiable} signals, and deploys SIDs in music recommendation~\cite{mei2025semantic}. BASIS differs in both supervision and interface: its tokenizer is supervised by typed KG relations rather than only content or co-occurrence; hard codes become frozen graph entities; and a separate adaptive SoftSID copy receives restricted ranking gradients---decoupling stable structural transfer from downstream adaptation.

\section{Problem Formulation}
Let $\mathcal U$ and $\mathcal I$ be the user and item sets, and let $\mathcal R^+\subseteq\mathcal U\times\mathcal I$ denote observed implicit feedback. The knowledge graph is $\mathcal G_K=(\mathcal E,\mathcal R_K,\mathcal T_K)$, where $\mathcal I\subseteq\mathcal E$ and each $(h,r,t)\in\mathcal T_K$ is a typed edge. Item $i$ has a fixed content vector $\mathbf x_i\in\mathbb R^{d_x}$. Given $\mathcal R^+$, $\mathcal G_K$, and item content, the goal is to learn user and item representations whose score $\hat y_{ui}$ ranks held-out positives above unobserved items.

BASIS maps item $i$ to a length-$L$ SID, $\mathbf s_i=(s_i^0,\ldots,s_i^{L-1})$. At level $\ell\in\{0,\ldots,L-1\}$, token $s_i^\ell\in\{0,\ldots,K_\ell-1\}$ indexes codebook $\mathbf C^\ell\in\mathbb R^{K_\ell\times d}$. The pretrained SID space is used in two forms. Hard tokens become level-specific code entities connected to items in the KG-compatible entity space. Soft assignments over the same codebooks produce differentiable semantic features from a separate adaptive copy. After relation-aware entity propagation and user--item graph convolution, the score $\hat y_{ui}$ is the inner product between the final user and item representations.

\section{Method}
\begin{figure*}[t]
  \centering
  \includegraphics[width=\textwidth]{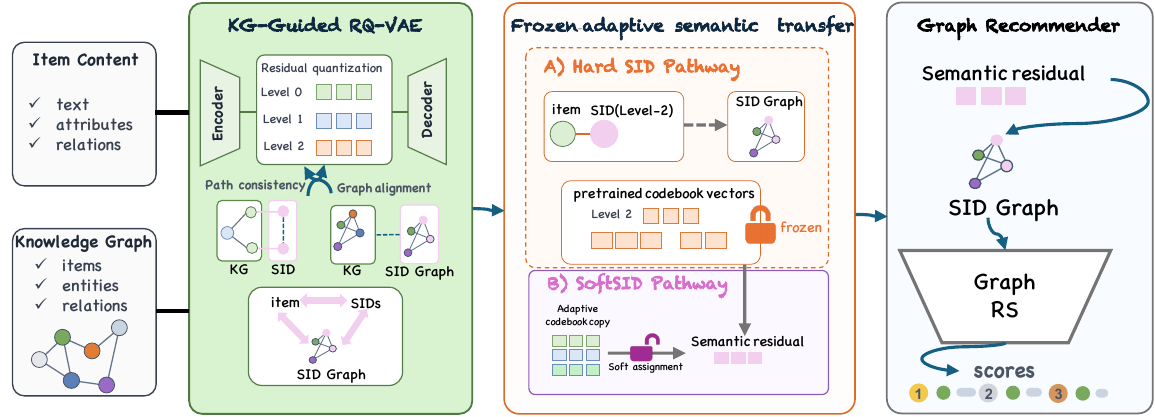}
  \caption{BASIS framework. A KG-guided RQ-VAE learns a hierarchical SID space supervised by KG path consistency and graph alignment. The Hard SID pathway (A) converts level-2 codes into a fixed-degree SID Graph with frozen semantic anchors; the SoftSID pathway (B) produces a differentiable semantic residual via adaptive soft assignments. The graph recommender combines both for knowledge-aware ranking.}
  \label{fig:overview}
\end{figure*}

Figure~\ref{fig:overview} illustrates the three-stage BASIS framework.
\textbf{Stage~1} (Figure~\ref{fig:overview}, left) trains a KG-guided RQ-VAE on item content.
Path consistency and graph alignment objectives organize the three-level residual code space so that items sharing KG entities or KG-derived neighborhoods receive geometrically compatible codes; this stage is responsible for relational preservation before any graph recommender is involved.
\textbf{Stage~2} (Figure~\ref{fig:overview}, center, pathway~A) converts the pretrained level-2 hard codes into typed item-to-code edges, forming a fixed-degree SID Graph; the corresponding code entities are initialized from pretrained codebook vectors and kept \emph{frozen} throughout recommendation training as stable semantic anchors.
\textbf{Stage~3} (Figure~\ref{fig:overview}, center, pathway~B and right) introduces a differentiable SoftSID residual via soft assignments over a separate adaptive codebook copy, and feeds both the SID Graph and the semantic residual into the graph recommender for ranking.
Because pathways A and B operate on independent codebook copies, recommendation gradients can refine the adaptive code-side semantics without disturbing the frozen relational anchors.

\subsection{KG-Guided Residual Semantic IDs}
The SID learner should preserve item content while reflecting the relational evidence that the downstream KG recommender would otherwise see only through sparse triples. We build on the RQ-VAE-based SID framework~\cite{rajput2023recommender} and augment it with two KG-guided objectives that organize the learned code space according to KG evidence. An encoder $E$ maps $\mathbf x_i$ to $\mathbf z_i$. Residual quantization starts with $\mathbf r_i^0=\mathbf z_i$ and recursively selects
\begin{align}
s_i^\ell &= \arg\min_k \|\mathbf r_i^\ell-\mathbf C_k^\ell\|_2^2, &
\mathbf r_i^{\ell+1} &= \mathbf r_i^\ell-\mathbf C_{s_i^\ell}^\ell,
\end{align}
for $\ell=0,\ldots,L-1$. The quantized representation is $\mathbf q_i=\sum_{\ell=0}^{L-1}\mathbf C_{s_i^\ell}^\ell$, and a decoder $D$ reconstructs $\hat{\mathbf x}_i=D(\mathbf q_i)$. Following~\citet{rajput2023recommender}, we adopt a content reconstruction loss $\mathcal L_{rec}=|\mathcal B|^{-1}\sum_{i\in\mathcal B}\|\mathbf x_i-\hat{\mathbf x}_i\|_2^2$ and, with $\operatorname{sg}[\cdot]$ denoting stop-gradient, a standard quantization loss
\begin{equation}
\begin{aligned}
\mathcal L_{quant}=\frac{1}{|\mathcal B|L}\sum_{i\in\mathcal B}\sum_{\ell=0}^{L-1}\Big(&
\|\operatorname{sg}[\mathbf r_i^\ell]-\mathbf C_{s_i^\ell}^\ell\|_2^2 \\
&+\beta\|\mathbf r_i^\ell-\operatorname{sg}[\mathbf C_{s_i^\ell}^\ell]\|_2^2\Big).
\end{aligned}
\end{equation}
Equation~(1) defines the nearest-neighbor codes exported to the recommender. The first-stage objective augments these standard RQ-VAE terms with two KG-guided losses proposed in this work:
\begin{equation}
\mathcal L_{RQ}=\underbrace{\mathcal L_{rec}+\lambda_q\mathcal L_{quant}}_{\text{standard RQ-VAE~\cite{rajput2023recommender}}}
 +\underbrace{\lambda_p\mathcal L_{path}+\lambda_g\mathcal L_{graph}}_{\text{proposed KG-guided terms}}.
\end{equation}

Rather than reconstructing KG triples inside the autoencoder, we propose to use observed KG relations to supervise the geometry of the selected code vectors. Two items are treated as prior neighbors when they share a tail entity in $\mathcal G_K$. Let $\mathcal P$ be the resulting item pairs and $\mathbf z_i^\ell=\mathbf C_{s_i^\ell}^\ell$ the selected level embedding. The \emph{path consistency loss} $\mathcal L_{path}$ encourages KG-related items to remain geometrically close across the first $k$ residual levels:
\begin{equation}
\mathcal L_{path}=\frac{1}{|\mathcal P|}\sum_{(i,j)\in\mathcal P}
\frac{1}{k}\sum_{\ell=0}^{k-1}\alpha_\ell\left(1-\cos(\mathbf z_i^\ell,\mathbf z_j^\ell)\right).
\end{equation}
For graph-level alignment, we further propose $\mathcal L_{graph}$ as a multi-positive contrastive objective over the quantized code space. Within each batch, two items that share at least one KG neighbor are treated as a positive pair. Let $\mathbf z_i = \operatorname{concat}_\ell(\mathbf z_i^\ell)$ denote the concatenated level embeddings; the contrastive loss pulls KG-neighbor pairs together while pushing all other in-batch items apart:
\begin{equation}
\mathcal L_{graph} = -\frac{1}{|\mathcal B|}\sum_{i\in\mathcal B}
\frac{1}{|\mathcal P_i|}\sum_{j\in\mathcal P_i}
\log\frac{\exp(\cos(\mathbf z_i,\mathbf z_j)/\tau)}
{\sum_{k\in\mathcal B}\exp(\cos(\mathbf z_i,\mathbf z_k)/\tau)},
\end{equation}
where $\mathcal P_i$ is the set of KG neighbors of item $i$ within the batch and $\tau$ is a temperature. This objective encourages items connected in the KG to receive geometrically compatible codes, organizing the discrete space according to relational evidence without requiring direct reconstruction of KG triples.

\subsection{Structural Hard-SID Pathway}
Once the KG-guided code space is learned, the hard pathway exposes it to graph recommenders as ordinary typed triples. For every item and retained level $\ell\in\mathcal S$ we add
\begin{equation}
(i,r_\ell,e_{\ell,s_i^\ell})\in\mathcal T_{SID},
\end{equation}
where $e_{\ell,k}$ is a level-specific code entity represented with the compact entity-id convention used by the KGCL data loader, and $r_\ell$ identifies the quantization level. Level offsets distinguish codes that share the same raw token value at different residual levels. Consequently, every item has exactly $|\mathcal S|$ outgoing semantic edges, in contrast to a native KG whose item-side degree may be zero. The hard SID Graph therefore supplies uniform structural connectivity without requiring the recommender to decode item content.

Residual levels have different empirical granularity. A coarse code can connect thousands of items and over-smooth their messages; the controlled level analysis therefore motivates the main choice $\mathcal S=\{2\}$. We initialize retained entity $e_{2,k}$ with $\mathbf a_k=\mathbf C_k^2$. These anchor embeddings are copied from the pretrained codebook and frozen throughout recommendation training. Relation-aware propagation scores edge $(h,r,t)$ as
\begin{align}
a_{hrt}^{m}&=\operatorname{LeakyReLU}\!\left(\mathbf 1^\top
 \left(\mathbf W_a[\mathbf g_h^m\Vert\mathbf g_t^m]\odot\mathbf e_r\right)\right),\\
\alpha_{hrt}^{m}&=\frac{\exp(a_{hrt}^{m})}
 {\sum_{(h,r',t')}\exp(a_{hr't'}^{m})},\\
\mathbf g_h^{m+1}&=\operatorname{Norm}\!\left(\mathbf g_h^m+
 \sum_{(h,r,t)}\alpha_{hrt}^{m}\mathbf g_t^m\right),
\end{align}
where $\mathbf e_r$ modulates attention through the shared projection $\mathbf W_a$, $\operatorname{Norm}$ denotes $\ell_2$ normalization, and both sums range over outgoing edges of $h$. After $M$ hops, $\mathbf h_i^{KG}=\mathbf g_i^M$ carries anchored code semantics. Locating the prior on code entities, rather than directly initializing item embeddings, leaves item parameters free to model individual collaborative behavior.

\subsection{Adaptive SoftSID Residual Pathway}
The hard pathway provides stable structural evidence, but a recommender still needs a way to adapt transferred semantics to ranking supervision. We add this flexibility through a restricted adaptive pathway that uses soft residual quantization while leaving the frozen entity copy unchanged. Starting from $\tilde{\mathbf r}_i^0=E(\mathbf x_i)$, each level computes a temperature-controlled distribution over code vectors and subtracts the weighted vector before the next level:
\begin{equation}
\begin{aligned}
p_{ik}^\ell&=\frac{\exp(-\|\tilde{\mathbf r}_i^\ell-\mathbf C_k^\ell\|_2^2/T)}
{\sum_{k'}\exp(-\|\tilde{\mathbf r}_i^\ell-\mathbf C_{k'}^\ell\|_2^2/T)},\\
\tilde{\mathbf z}_i^\ell&=\sum_k p_{ik}^\ell\mathbf C_k^\ell,\qquad
\tilde{\mathbf r}_i^{\ell+1}=\tilde{\mathbf r}_i^\ell-\tilde{\mathbf z}_i^\ell.
\end{aligned}
\end{equation}
The temperature $T$ is linearly annealed during recommendation training. Level weights $w_\ell$ combine the soft embeddings, and a projection maps them to the recommender dimension:
\begin{equation}
\tilde{\mathbf z}_i=P\left(\sum_\ell w_\ell\tilde{\mathbf z}_i^\ell\right),\qquad
\mathbf h_i^{0}=\mathbf h_i^{KG}+\gamma\tilde{\mathbf z}_i.
\end{equation}
Here $\mathbf h_i^{KG}$ is the relation-aware item representation after KG propagation, and $\mathbf h_i^0$ initializes collaborative propagation. When $d$ matches the recommender dimension, $P$ is the identity; otherwise it is a learned linear projection. We compare several adaptation scopes--frozen SoftSID, codebook-only fine-tuning, last-encoder-layer fine-tuning, and full RQ-VAE fine-tuning--and use codebook-only adaptation in the main configuration. The encoder, decoder, and copied entity anchor remain frozen. On MIND-F, level aggregation fixes $w_2=1$ and all other weights to zero; the Alibaba adaptive variant learns $\mathbf w=\operatorname{softmax}(\boldsymbol\omega)$ and adds only $L$ level logits. Thus the frozen anchor preserves the pretrained semantic reference, while the adaptive code-side copy can respond to recommendation supervision.

For $N$ items and retained level set $\mathcal S$, the hard interface adds exactly $N|\mathcal S|$ item-to-code triples. A SoftSID pass costs $O(Nd\sum_\ell K_\ell)$ distance computations when all catalog items are refreshed and stores $O(N\sum_\ell K_\ell)$ assignment weights if cached. The frozen anchor adds no trainable parameters. In the codebook-only setting, the adaptive RQ-VAE trainable scope is $d\sum_\ell K_\ell$ codebook parameters, plus $L$ scalar logits when learnable level aggregation is enabled.

\subsection{Recommendation and KG Objectives}
BASIS is designed as a plug-in augmentation for existing KG-aware recommenders. The recommendation and KG objectives in this section are inherited from the three backbone methods---KGCL~\cite{yang2022knowledge}, KGIN~\cite{wang2021learning}, and KGRec~\cite{yang2023knowledge}---and are retained without modification. BASIS introduces the SID interface (Stages 1 and 2) and the SoftSID residual (Stage 3) on top of these backbones; the training objectives below drive the backbone itself.

Starting from $\mathbf h_i^0$ and trainable user embeddings $\mathbf h_u^0$, LightGCN-style propagation over the interaction graph is
\begin{align}
\mathbf h_u^{k+1}&=\sum_{i\in\mathcal N_u}
\frac{\mathbf h_i^k}{\sqrt{|\mathcal N_u||\mathcal N_i|}}, &
\mathbf h_i^{k+1}&=\sum_{u\in\mathcal N_i}
\frac{\mathbf h_u^k}{\sqrt{|\mathcal N_i||\mathcal N_u|}}.
\end{align}
The final representations sum all propagation depths, and $\hat y_{ui}=\bar{\mathbf h}_u^\top\bar{\mathbf h}_i$. For triplet $(u,i,j)$ with positive $i$ and sampled negative $j$, the recommender uses the Bayesian personalized ranking objective~\cite{rendle2009bpr}:
\begin{equation}
\mathcal L_{BPR}=-\log\sigma(\hat y_{ui}-\hat y_{uj}).
\end{equation}
For contrastive learning, we independently subsample two KG/SID edge sets and encode each with relation-aware propagation. Item-wise agreement between these KG views determines the retention probabilities for two user--item graph views. Re-encoding the paired KG and interaction views yields InfoNCE losses $\mathcal L_{cl}^{u}$ and $\mathcal L_{cl}^{i}$. The collaborative-filtering objective is
\begin{equation}
\mathcal L_{CF}=\mathcal L_{BPR}+\lambda_{reg}\mathcal L_{reg}
+\lambda_{cl}(\mathcal L_{cl}^{u}+\mathcal L_{cl}^{i})+\mathcal L_{aux}.
\end{equation}
Here $\mathcal L_{reg}$ regularizes the sampled user, positive-item, and negative-item embeddings. In auxiliary variants, $\mathcal L_{aux}$ can contain RQ reconstruction, path consistency, graph alignment, and code-usage balance; all four weights are zero in the main configuration.

Recommendation training also preserves the KG objective inherited from the graph backbone. For positive triple $(h,r,t)$ and corrupted tail $t^-$, define $d_r(h,t)=\|\mathbf g_h+\mathbf e_r-\mathbf g_t\|_2^2$. The translation loss is~\cite{bordes2013translating}
\begin{equation}
\mathcal L_{KG}=-\log\sigma\!\left(d_r(h,t^-)-d_r(h,t)\right)
 +\lambda_{KG}\mathcal L_{KG\text{-}reg}.
\end{equation}
Each epoch first updates the recommender and adaptive SoftSID code-side parameters with $\mathcal L_{CF}$, then updates trainable entity and relation parameters with $\mathcal L_{KG}$. Stage 1 separately optimizes $E$, $D$, and the codebooks with $\mathcal L_{RQ}$. In Stage 3, the encoder, decoder, and copied entity anchors remain frozen in both update phases. This alternating schedule preserves the semantic reference while ranking and graph contrastive supervision refine its adaptive code-side copy.

\section{Experiments}

\subsection{Experimental Setup}
\paragraph{Research questions.}
We organize the experiments around four questions. \textbf{RQ1} asks whether BASIS consistently improves each native KG backbone across all three datasets (Table~\ref{tab:overall}). \textbf{RQ2} isolates the contribution of each stage---hard SID connectivity, semantic anchoring, soft adaptation, and level selection---via pathway and level ablations (Tables~\ref{tab:ablation-pathway}--\ref{tab:level-selection}). \textbf{RQ3} asks whether catalog-wide semantic connectivity changes long-tail recall and recommendation coverage (Table~\ref{tab:tail}). \textbf{RQ4} measures sensitivity to key hyperparameters (Figure~\ref{fig:sensitivity}).

\paragraph{Datasets.}
We evaluate on MIND-F~\cite{wu2020mind}, Alibaba-iFashion-small~\cite{wang2021learning}, and KGRec-Sound~\cite{oramas2017sound}, covering news, fashion, and music recommendation. MIND-F has sparse item-side relational evidence, while Alibaba and KGRec-Sound contain denser item-side structures. Each dataset is split into train/validation/test sets in a 7:1:2 ratio. Dataset statistics are summarized in Table~\ref{tab:data}.

\begin{table}[t]
\centering
\caption{Dataset statistics after preprocessing.}
\label{tab:data}
\setlength{\tabcolsep}{4pt}
\small
\begin{tabular}{lrrr}
\toprule
Statistic & MIND-F & Alibaba & KGRec-Sound \\
\midrule
Users & 100,000 & 114,737 & 20,000 \\
Items & 30,577 & 30,040 & 21,533 \\
Interactions & 2,976,685 & 1,781,093 & 2,117,698 \\
KG triples & 148,568 & 30,040 & 169,815 \\
Relations & 512 & 51 & 1 \\
\bottomrule
\end{tabular}
\end{table}

\paragraph{Baselines and backbones.}
The reference baselines are grouped into three categories matching the table structure. \emph{CF-based}: NGCF~\cite{wang2019ngcf} propagates embeddings over the user-item graph via neural message passing; LightGCN~\cite{he2020lightgcn} simplifies this by removing feature transformation and nonlinear activation; GDCF~\cite{zhang2022geometric} disentangles user preferences via geometric representations in collaborative filtering. \emph{KG-aware}: RippleNet~\cite{wang2018ripplenet} propagates user preferences along KG relational paths; KGAT~\cite{wang2019kgat} applies attention-based aggregation over the user-item-entity graph; LKGR~\cite{chen2022modeling} models scale-free KG structures in hyperbolic space; KMDCL~\cite{li2025mask} applies mask-diffusion-based contrastive learning for knowledge-aware recommendation; MKGCL~\cite{zhang2024mixed} employs mixed-curvature graph contrastive learning with KG enhancement; SPARK~\cite{wang2025spark} uses adaptive low-rank KG modeling in hybrid geometric spaces. \emph{Contrastive}: SGL~\cite{wu2020self} augments training with self-supervised views of the interaction graph; SimGCL~\cite{yu2022graph} achieves strong contrastive performance without explicit graph augmentation; AdaMCL~\cite{zhu2023adamcl} adaptively fuses multi-view contrastive signals for collaborative filtering.

The three backbone methods for the controlled comparison are KGCL~\cite{yang2022knowledge}, which applies contrastive learning over KG-aware views; KGIN~\cite{wang2021learning}, which models user intents through relational path aggregation; and KGRec~\cite{yang2023knowledge}, which rationalizes KG signals for recommendation. Each backbone is evaluated under four versions: \emph{Native KG} uses the original item-side graph; \emph{SID Graph} replaces item-side KG edges with level-2 SID triples; \emph{L2 Anchor} additionally initializes and freezes the level-2 code entities as semantic anchors; and \emph{Full BASIS} adds the codebook-only adaptive SoftSID residual. This design makes every comparison a stage-wise transition within the same backbone rather than across different model families.

\paragraph{Evaluation and statistics.}
We rank the full item catalog after masking each user's training items and report Recall@20 and NDCG@20 as primary metrics. Model selection uses validation Recall@20 with early stopping. Statistical significance is assessed using a two-sided paired
$t$-test at the $p<0.05$ level.

\paragraph{Implementation details.}
Graph and code dimensions are 32 on MIND-F and KGRec-Sound and 128 on Alibaba. Dataset-specific learning rates, contrastive coefficients, and dropout values are selected on validation Recall@20. Full BASIS always retains the L2 entity anchor and limits recommendation-driven RQ-VAE updates to the adaptive codebook; the encoder, decoder, and copied anchor remain frozen. SoftSID uses residual fusion, temperature annealing, and a validation-selected residual weight and codebook learning-rate multiplier. All recommenders train for at most 1,000 epochs under the same early-stopping rule.

\FloatBarrier

\subsection{Overall Performance across Backbones}
\begin{center}
\centering
\captionof{table}{Overall recommendation performance. Best results per dataset are \textbf{bolded}; second-best are \underline{underlined}.}
\label{tab:overall}
\setlength{\tabcolsep}{1.6pt}
\renewcommand{\arraystretch}{0.74}
\footnotesize
\begin{tabular}{lcccccc}
\toprule
& \multicolumn{2}{c}{MIND-F} & \multicolumn{2}{c}{Alibaba} & \multicolumn{2}{c}{KGRec-Sound} \\
\cmidrule(lr){2-3}\cmidrule(lr){4-5}\cmidrule(lr){6-7}
Method & R@20 & N@20 & R@20 & N@20 & R@20 & N@20 \\
\midrule
\HSIDOverallRows
\bottomrule
\end{tabular}
\end{center}

Table~\ref{tab:overall} addresses RQ1. The upper block provides broader context against reference baselines; the lower block isolates the native-to-BASIS transition for each backbone, with intermediate ablation stages deferred to Section~\ref{sec:ablation}.

\paragraph{Performance under sparse KG coverage (MIND-F).}
MIND-F is the most revealing setting because its item-side KG coverage is highly incomplete---only a fraction of items possess native KG edges, leaving the majority of item representations reliant solely on collaborative signals. Under these conditions, BASIS yields substantial and consistent improvements across all three backbones. KGCL advances from R@20 .0282 to .0729 (+158.5\%), KGIN from .0279 to .0713 (+155.6\%), and KGRec from .0304 to .0741 (+143.8\%). The magnitude of these gains reflects the core mechanism of BASIS: by constructing a catalog-wide SID graph, every item receives a content-derived relational interface regardless of its native KG degree, enabling effective message passing for items that would otherwise remain structurally isolated.

\paragraph{Performance under denser KG coverage (Alibaba and KGRec-Sound).}
When native KG coverage is more complete, as on Alibaba and KGRec-Sound, the improvements are more moderate yet remain consistent across all backbone-dataset combinations. On Alibaba, BASIS-KGCL reaches R@20 .0930 versus .0897 native (+3.7\%)---a meaningful gain given that the native baseline is already strong. On KGRec-Sound, BASIS lifts KGCL from .0716 to .0831 (+16.1\% R@20) and KGIN from .0826 to .0902 (+9.2\% R@20). These results suggest that even when native triples cover most items, the structured SID interface supplies complementary semantic connectivity that the KG alone does not provide---likely because SID codes organize content geometry in ways that are not captured by the original relational schema.

\paragraph{Comparison with reference baselines.}
On MIND-F, all three BASIS variants exceed AdaMCL (.0365 R@20) by over 95\% relatively. On Alibaba, BASIS-KGCL (.0930) surpasses AdaMCL (.0882) by 5.4\%. On KGRec-Sound, AdaMCL remains the overall best, which we attribute to its dataset-specific advantages: KGRec-Sound has only one KG relation type (Table~\ref{tab:data}), limiting the relational diversity available for KG-guided SID learning, while AdaMCL's contrastive CF objective benefits directly from the dataset's dense collaborative signals. Nonetheless, BASIS consistently improves all three native KG backbones on this dataset, confirming that the SID interface is a reliable augmentation across varying KG regimes.

\subsection{Ablation Studies}
\label{sec:ablation}
Table~\ref{tab:ablation-pathway} addresses RQ2 using KGCL as the representative backbone. Each row removes one component from the full BASIS configuration to isolate its contribution. Removing the entire SID interface (\emph{w/o SID interface}) recovers the native KG baseline, confirming that all gains stem from the proposed components. Removing the semantic anchor (\emph{w/o anchor and SoftSID}) replaces frozen code entities with randomly initialized ones, which substantially degrades performance and demonstrates that pretrained codebook vectors---not merely additional graph edges---are responsible for the improvement. Removing the hard SID graph (\emph{w/o hard SID graph}) eliminates catalog-wide structural connectivity, producing a larger drop than removing SoftSID alone, which suggests that fixed-degree SID connectivity is the primary driver of ranking gains. The KG-guided loss ablations show that both path consistency and graph alignment contribute to downstream performance, validating the Stage 1 training objectives. Notably, the near-identical results between \emph{w/o anchor and SoftSID} and \emph{w/o SID interface} indicate that SID graph edges without pretrained semantic anchors provide almost no benefit over the native KG baseline---structural connectivity alone is insufficient, and the quality of the code-entity initialization is what makes the difference. Meanwhile, the gap between \emph{w/o SoftSID} and the full BASIS configuration confirms that the adaptive codebook copy adds a complementary gain on top of the frozen structural interface, consistent with the design goal of separating stable semantic transfer from ranking-driven adaptation.

\FloatBarrier

\begin{center}
\centering
\captionof{table}{Pathway and loss ablation. Cells report mean values only.}
\label{tab:ablation-pathway}
\setlength{\tabcolsep}{2.2pt}
\renewcommand{\arraystretch}{0.86}
\footnotesize
\begin{tabular}{lcccc}
\toprule
& \multicolumn{2}{c}{MIND-F} & \multicolumn{2}{c}{Alibaba} \\
\cmidrule(lr){2-3}\cmidrule(lr){4-5}
Variant & R@20 & N@20 & R@20 & N@20 \\
\midrule
\HSIDPathwayRows
\bottomrule
\end{tabular}
\end{center}

\subsection{SID Level Selection}
Not all residual levels are equally useful as a hard SID interface. Coarser levels (e.g., Level 0) partition items into broad clusters and risk over-smoothing messages when shared by thousands of items, whereas finer levels encode more item-specific semantics. Table~\ref{tab:level-selection} confirms this intuition: Level 2 alone outperforms both Level 0 and Level 1 as single-level choices, and combining all levels actually hurts compared to using Level 2 alone. This pattern suggests that the richest residual captures the most discriminative semantic distinctions, and that mixing coarser granularities dilutes rather than enriches the signal. Accordingly, the main configuration fixes $\mathcal{S} = \{2\}$.

\begin{center}
\centering
\captionof{table}{SID level selection analysis.}
\label{tab:level-selection}
\setlength{\tabcolsep}{2.2pt}
\renewcommand{\arraystretch}{0.86}
\footnotesize
\begin{tabular}{lcccc}
\toprule
& \multicolumn{2}{c}{MIND-F} & \multicolumn{2}{c}{Alibaba} \\
\cmidrule(lr){2-3}\cmidrule(lr){4-5}
Retained level & R@20 & N@20 & R@20 & N@20 \\
\midrule
\HSIDLevelRows
\bottomrule
\end{tabular}
\end{center}

\subsection{Long-tail Analysis}
\begin{center}
\centering
\captionof{table}{Popularity-aware ranking from available bucket summaries.}
\label{tab:tail}
\setlength{\tabcolsep}{2.6pt}
\renewcommand{\arraystretch}{0.88}
\footnotesize
\begin{tabular}{llccc}
\toprule
Dataset & Version & Tail R@20 & Mid R@20 & Head R@20 \\
\midrule
\HSIDLongtailRows
\bottomrule
\end{tabular}
\end{center}

Table~\ref{tab:tail} addresses RQ3 by examining how the semantic interface affects items at different popularity levels. On MIND-F, progressive semantic augmentation yields clear tail and mid-frequency gains, with the L2 Anchor step providing the largest lift for tail items---consistent with the hypothesis that frozen semantic anchors transfer relational evidence to items that lack native KG edges. Head-item performance is more stable across stages, suggesting that collaborative signals already provide sufficient supervision for popular items. On Alibaba, the pattern is less pronounced given its denser native coverage, but BASIS still maintains or improves across all buckets, indicating that catalog-wide SID connectivity does not come at the cost of head-item quality.

\subsection{Hyperparameter Sensitivity}
\begin{figure}[t]
  \centering
  \includegraphics[width=\columnwidth]{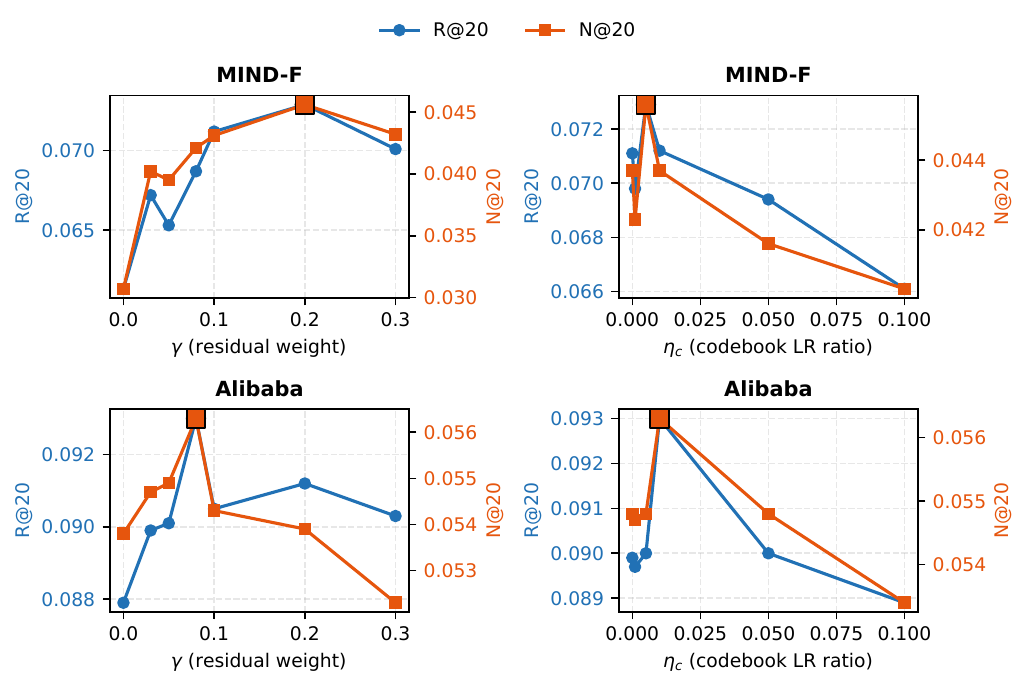}
  \caption{Hyperparameter sensitivity on MIND-F and Alibaba. Left: residual weight $\gamma$ controls semantic injection strength. Right: codebook learning-rate ratio $\eta_c$ controls adaptation speed.}
  \label{fig:sensitivity}
\end{figure}

Figure~\ref{fig:sensitivity} addresses RQ4 by varying the residual weight $\gamma$ and the codebook learning-rate ratio $\eta_c$ independently. Both parameters exhibit a clear unimodal response: performance peaks at moderate values and degrades symmetrically on either side. For $\gamma$, too small a value fails to inject sufficient semantic signal, while too large a value overwhelms the collaborative representation; the sweet spot is consistent across datasets. For $\eta_c$, very low values freeze the adaptive codebook too tightly to ranking supervision, whereas very high values overwrite the pretrained semantic reference. The graceful degradation in both directions suggests that the frozen-adaptive decoupling makes BASIS robust to reasonable hyperparameter variation.

\FloatBarrier
\raggedbottom

\section{Conclusion}
We presented BASIS, a plug-in framework that uses the observed KG as a relational teacher for hierarchical Semantic ID learning. BASIS distills KG evidence into content-derived residual codes, exposes selected hard codes as a fixed-degree SID graph with frozen semantic anchors, and adapts a separate SoftSID residual through restricted code-side updates---decoupling stable structural transfer from ranking-driven adaptation. Experiments on three datasets with three KG-aware backbones show consistent improvements over native KG propagation, with the largest gains in sparse-KG regimes. Ablation studies confirm that semantic anchoring, not merely structural connectivity, drives the improvement. Future work includes extending the SID interface to dynamic KGs and exploring cross-domain transfer of pretrained SID codebooks.

\bibliography{BASIS}

\end{document}